\documentclass[aps,prd,onecolumn,10pt,notitlepage,nofootinbib]{revtex4-2}
\usepackage{amsmath,amssymb,amsthm,booktabs,placeins}
\usepackage{xcolor}
\usepackage[colorlinks=true,citecolor=red,linkcolor=black,urlcolor=black]
  {hyperref}
\makeatletter
\DeclareRobustCommand{\RedCite}[1]{%
  \begingroup
  \let\citationleft\NAT@open
  \let\citationright\NAT@close
  \def\NAT@open{\textcolor{black}{\citationleft}}%
  \def\NAT@close{\textcolor{black}{\citationright}}%
  \textcolor{red}{\cite{#1}}%
  \endgroup}
\makeatother
\DeclareRobustCommand{\BlueEqref}[1]{%
  \begingroup\hypersetup{linkcolor=blue}%
  \textup{\textcolor{black}{(}\textcolor{blue}{\ref{#1}}%
  \textcolor{black}{)}}%
  \endgroup}
\DeclareRobustCommand{\RoadmapRef}[1]{%
  \begingroup\hypersetup{linkcolor=red}\color{red}\ref{#1}\endgroup}
\newtheorem{theorem}{Theorem}
\AtBeginDocument{\setlength{\tabcolsep}{5pt}}
\newcommand{\ii}{\mathrm{i}}
\newcommand{\dd}{\,\mathrm{d}}
\begin{document}
\title{Fixed-Mode Deficit Sensitivities in Finite-Core Cosmic-String Scattering}
\author{G. G. L. Nashed}
\affiliation{Centre for Theoretical Physics, The British University in Egypt,
Egypt}
\begin{abstract}
For a fixed partial wave of a scalar field, how accurately must the interior
solution of a finite-radius cosmic string be computed to resolve a change in
scattering phase? In the constant-curvature core, the regular Frobenius solution
reduces to the flat-space Bessel mode at zero deficit. We bound its omitted
coefficients at the core surface. Cauchy's estimate then gives truncation bounds
for each deficit derivative of the field and of its radial slope. A lower bound
on the matching denominator converts these estimates into an error bound for the
first phase derivative along the branch from zero deficit. In six modes the
differentiated series lies closer to the hypergeometric reference than either
centered difference tested. A separate integration of the radial equation agrees
with the same reference to within $7\times10^{-9}$ in relative terms. Exterior
Airy tests and the relation between the mixed phase derivative and the real-axis
Jost function give two applications of the matching calculation. The bounds
treat the frequency and angular index as fixed.
\end{abstract}
\maketitle
\section{Introduction}

An exterior wave equation requires a radial condition as well as an angular
period. For a straight string the exterior is locally flat and the missing
azimuthal angle changes the Bessel order of each nonzero angular mode. Vilenkin
derived the weak-field metric, and Vilenkin and Shellard describe the relation
between the deficit and the string source
\RedCite{Vilenkin1981,VilenkinShellard1994}. Cheeger and Taylor analyzed
diffraction by conical singularities, while Deser and Jackiw calculated
scattering on the cone \RedCite{CheegerTaylorI,CheegerTaylorII,DeserJackiw}. For
an ideal cosmic string, exact scalar wave propagation and its diffraction and
lensing consequences were studied in
Refs.~\RedCite{Suyama2006,Fernandez2016,Fernandez2017}.

The condition at the tip matters when the string is idealized as a singular
axis. Kay and Studer described the admissible self-adjoint boundary
conditions~\RedCite{KayStuder}. Spinelly, Bezerra de Mello, and Bezerra treated
the contact term due to curvature coupling, and Barroso and Pitelli studied the
corresponding dependence of wave-packet scattering on the axis
condition~\RedCite{Spinelly2001,BarrosoPitelli}. With a finite core the regular
interior solution supplies the two quantities needed for matching at the
surface. Allen and Ottewill studied finite-radius cores with curvature coupling.
Allen, Kay, and Ottewill showed that the choice of core can matter even for
observables far from the
string~\RedCite{AllenOttewill1990,AllenKayOttewill1996}.

We choose the Gott--Hiscock core, for which the transverse curvature is constant
up to the matching surface \RedCite{Gott1985,Hiscock1985,Koike2024}. Gravitation
coupled to a vortex gives other interior profiles
\RedCite{NielsenOlesen,Garfinkle1985,LagunaMatzner1987,SantosMello2015}. Silva
and Mohammadi computed scattering in this setting using a partial-wave method
adapted to the asymptotic cone \RedCite{SilvaMohammadi2021,SilvaMohammadi2025}.
Flux-bearing strings supply a separate class of scattering and vacuum-current
examples \RedCite{AlfordWilczek,SitenkoMishchenko,Bezerra2015}. In the present
model the scalar is neutral, so the core profile affects the mode through the
radial metric and the term $\xi R$.

The connection with vacuum polarization is through the radial Green function.
For a thin string, Refs.~\RedCite{Helliwell1986,Linet1987,Frolov1987} computed
vacuum quantities on the cone, and Fursaev isolated conical terms in the heat
kernel~\RedCite{Fursaev1994}. For a thick string, Khusnutdinov and Bordag
studied the ground-state energy at small source density, and Khusnutdinov and
Khabibullin considered general deficit
\RedCite{KhusnutdinovBordag,KhusnutdinovKhabibullin}. Later calculations
reported the local energy density and stress tensor
\RedCite{Koike2024,Graham2025}. Graham and Weigel related the radial Green
function to the Jost function and used it to calculate the total
energy~\RedCite{GrahamWeigel2026}. We use the same core to answer a local
numerical question in parameter space: for a prescribed mode, how does
truncation of the regular series affect $\partial_\epsilon\vartheta_\ell$?

Sections~\RoadmapRef{sec:core-series} and \RoadmapRef{sec:truncation} give the
recurrence and bounds. The matching estimate is in
Sec.~\RoadmapRef{sec:matching}, followed by numerical tests in
Sec.~\RoadmapRef{sec:validation} and the conclusions in
Sec.~\RoadmapRef{sec:conclusion}. Appendix~\RoadmapRef{sec:jost} relates the
phase to the Jost convention. Appendix~\RoadmapRef{sec:finite} reports the
finite angular sum.

\section{Regular interior series}\label{sec:core-series}
Let $k>0$, $\ell\in\mathbb N_0$, $\xi\geq0$, $\sigma=1+\epsilon$ and
$d=\epsilon(2+\epsilon)$. The angular period is $2\pi/\sigma$.
The unit-radius core has $p=(\sigma^2-dr^2)^{-1/2}$ and $R=2d$. The exterior has
$p=1$ and $R=0$. The interior radial equation is
\begin{equation}
 (\sigma^2-dr^2)y''+
 \left(\frac{\sigma^2}{r}-2dr\right)y'
 +\left(k^2-2\xi d-\frac{\sigma^2\ell^2}{r^2}\right)y=0.
 \label{ode}
\end{equation}
Choose the positive, deficit-independent normalization
\begin{equation}
 y(r,\epsilon)=r^\ell\sum_{n=0}^{\infty}a_n(\epsilon)r^{2n},
 \qquad a_0=\frac{(k/2)^\ell}{\ell!}.
\end{equation}
This gives $y(r,0)=J_\ell(kr)$ and does not change the phase.
Substitution in Eq.~\BlueEqref{ode} gives
\begin{align}
 a_{n+1}&=h_n a_n,\qquad
 Q_n=(\ell+2n)(\ell+2n+1)+2\xi,\qquad
 D_n=4(n+1)(n+\ell+1),\label{rec}\\
 h_n(\epsilon)&=\frac{dQ_n-k^2}{\sigma^2D_n}
       =\frac{Q_n-(Q_n+k^2)/\sigma^2}{D_n}.\label{h}
\end{align}
In particular, no division by $d$ occurs. For $j\geq1$,
\begin{equation}
 h_n^{(j)}(\epsilon)=
 \frac{(-1)^{j+1}(j+1)!(Q_n+k^2)}{D_n\sigma^{j+2}},\qquad
 a_{n+1}^{(j)}=\sum_{s=0}^j\binom js h_n^{(s)}a_n^{(j-s)}.
 \label{jets}
\end{equation}
The boundary values and their derivatives are therefore
\begin{equation}
 u^{(j)}=\sum_{n\geq0}a_n^{(j)},\qquad
 v^{(j)}=\sum_{n\geq0}(\ell+2n)a_n^{(j)}.\label{uv}
\end{equation}

\section{Fixed-mode truncation bounds}\label{sec:truncation}
Fix a real interval $0\leq\epsilon\leq E$ and a Cauchy radius $0<a<1$.
Put
\begin{equation}
 D=(E+a)(2+E+a),\qquad c=(1-a)^2,\qquad
 \rho=\frac{1/4+(7/4)D}{c}.
 \label{rho}
\end{equation}
Assume $\rho<1$. For example $E=a=1/100$ gives $\rho<0.328$.
Define the nonnegative sequence
\begin{equation}
 A_0=a_0,\qquad
 A_{n+1}=\frac{k^2+DQ_n}{cD_n}A_n.
 \label{majorant}
\end{equation}

\begin{theorem}[Interior tails and all finite parameter derivatives]
Let $N\geq\max\{1,k,\ell,\sqrt\xi\}$ be an integer and let $u_N,v_N$
be Eq.~\BlueEqref{uv} truncated after $n=N$ (inclusive), so that the first
omitted
coefficient has index $N+1$. Set
\begin{align}
 U_N&=A_N\frac{\rho}{1-\rho},\\
 V_N&=A_N\rho\left(\frac{\ell+2N}{1-\rho}
                         +\frac{2}{(1-\rho)^2}\right).
 \label{tails}
\end{align}
For every real $\epsilon\in[0,E]$ and integer $j\geq0$,
\begin{equation}
 |u^{(j)}-u_N^{(j)}|\leq j!a^{-j}U_N,\qquad
 |v^{(j)}-v_N^{(j)}|\leq j!a^{-j}V_N.
 \label{cauchy}
\end{equation}
For each fixed $k$, $\ell$, and $\xi$ satisfying the stated hypotheses, the
boundary series are holomorphic in a complex neighborhood of the real interval.
Consequently, Eq.~\BlueEqref{jets} can be summed term by term. The bound is not
uniform as $k$ or $\ell$ tends to infinity.
\end{theorem}
\begin{proof}
For any complex $z$ within distance $a$ of $[0,E]$,
$|z(2+z)|\leq D$ and $|1+z|^2\geq c$. Equation~\BlueEqref{h} in its
first form implies $|h_n(z)|\leq(k^2+DQ_n)/(cD_n)$, hence
$|a_n(z)|\leq A_n$. Moreover,
\begin{equation}
 \frac{Q_n}{D_n}\leq
 1+\frac{\ell^2}{4(n+1)^2}+\frac{\xi}{2(n+1)^2}.
 \label{qbound}
\end{equation}
To check the sign without an asymptotic argument, the right side minus
the left side equals
\begin{equation}
 \frac{\ell^3+2\ell\xi+3\ell n+3\ell+6n^2+10n+4}
 {4(n+1)^2(\ell+n+1)}\geq0.
\end{equation}
For $n\geq N$, the assumptions $N\geq k$, $N\geq\ell$, and $N\geq\sqrt\xi$ give
$k^2/D_n\leq1/4$, $\ell^2/[4(n+1)^2]\leq1/4$, and $\xi/[2(n+1)^2]\leq1/2$,
respectively.
Thus $A_{n+1}/A_n\leq\rho$. In particular, $|a_{N+j}|\leq A_N\rho^j$ for
$j\geq1$, which gives $U_N=A_N\sum_{j\geq1}\rho^j$. For the radial derivative,
the tail is bounded by
$A_N\sum_{j\geq1}(\ell+2N+2j)\rho^j$. Summing the geometric and
arithmetico-geometric series gives
Eq.~\BlueEqref{tails} throughout those complex disks. Normal convergence
proves holomorphy. Applying Cauchy's derivative estimate on the radius
$a$ circle about each real center gives Eq.~\BlueEqref{cauchy}.
\end{proof}

The constants depend on $(k,\ell,\xi)$. The uniformity in Theorem~1 is with
respect to the deficit on $[0,E]$.
\section{Matching, phase continuation, and error
propagation}\label{sec:matching}
Write $\nu=\sigma\ell$, $H_\nu=Y_\nu+\ii J_\nu$, with primes on
Bessel functions denoting argument derivatives. Define
\begin{equation}
 F=kH_\nu'(k)u-H_\nu(k)v.
 \label{F}
\end{equation}
At $\epsilon=0$, $F=2/\pi$. For real parameters $F$ cannot vanish:
the real and imaginary parts act on $(u,v)$ through a real matrix
whose determinant is $-2/\pi$, by the Bessel Wronskian~\RedCite{DLMFWronskian}.
Vanishing
$u$ and $v$ would contradict uniqueness of the nonzero regular solution.
The phase can thus be followed continuously from zero deficit by integrating
\begin{equation}
 \vartheta_\ell(k,\epsilon)=\int_0^\epsilon
       \operatorname{Im}\frac{F_\epsilon(k,t)}{F(k,t)}\dd t.
 \label{phase}
\end{equation}
Since $F$ is nonzero on the integration path and $F(0)$ is positive,
Eq.~\BlueEqref{phase} fixes the phase by continuation from zero deficit.
The derivative entering the integral is
\begin{equation}
 F_\epsilon=k\ell(\partial_\nu H_\nu')u+kH_\nu'u_\epsilon
                    -\ell(\partial_\nu H_\nu)v-H_\nu v_\epsilon.
 \label{Fe}
\end{equation}
At $\ell=0$ all order-sensitivity terms vanish.

Write $F_N$ and $G_N$ for the determinants obtained by truncating the
interior data in $F$ and $F_\epsilon$, respectively. The propagated tail
bounds are
\begin{align}
 B_F&=|kH_\nu'|U_N+|H_\nu|V_N,\\
 B_G&=|k\ell\partial_\nu H_\nu'|U_N+
       |\ell\partial_\nu H_\nu|V_N+\frac{1}{a}B_F.
\end{align}
The term $B_F/a$ follows from $|u_\epsilon-(u_N)_\epsilon|\leq U_N/a$ and
$|v_\epsilon-(v_N)_\epsilon|\leq V_N/a$. Hence $|F-F_N|\leq B_F$ and
$|F_\epsilon-G_N|\leq B_G$. For $m=|F_N|-B_F>0$, the quotient error is bounded
by
\begin{equation}
 \left|\operatorname{Im}\frac{F_\epsilon}{F}
       -\operatorname{Im}\frac{G_N}{F_N}\right|
 \leq\frac{B_G}{m}+\frac{|G_N|B_F}{m|F_N|}.
 \label{quotienterror}
\end{equation}

Equation~\BlueEqref{quotienterror} assumes exact exterior Bessel functions.
A numerical enclosure would also have to bound their evaluation error
and roundoff. On the compact deficit interval, $|F|$ has a positive
minimum and $B_F$ tends to zero uniformly with $N$. Thus $m>0$ throughout
the interval once $N$ is large enough. Integrating the quotient bound
controls the error in the continued phase.

For the real matching matrix $M$, $s_{\min}(M)s_{\max}(M)=2/\pi$ by the
Wronskian. Inserting $s_{\max}(M)\leq\|M\|_{\mathrm{F}}$ into $|F|\geq
s_{\min}(M)\sqrt{u^2+v^2}$ gives
\begin{equation}
 |F|\geq\frac{2\sqrt{u^2+v^2}}{\pi\|M\|_{\mathrm{F}}},\qquad
 \|M\|_{\mathrm{F}}^2=k^2(J_\nu'^2+Y_\nu'^2)+J_\nu^2+Y_\nu^2 .
\end{equation}
For higher deficit derivatives, let $H^{[s]}=\partial_\nu^s H_\nu(k)$ and
$H^{\prime[s]}=\partial_\nu^s H_\nu'(k)$. The product rule gives
\begin{equation}
 \partial_\epsilon^jF=\sum_{s=0}^j\binom js\ell^s
 \big(kH^{\prime[s]}u^{(j-s)}-H^{[s]}v^{(j-s)}\big).
\end{equation}
In particular,
\begin{equation}
 \partial_\epsilon^3\vartheta_\ell
 =\operatorname{Im}\left(
 \frac{F_{\epsilon\epsilon\epsilon}}{F}
 -3\frac{F_{\epsilon\epsilon}F_\epsilon}{F^2}
 +2\frac{F_\epsilon^3}{F^3}\right).
\end{equation}
\section{Numerical validation}\label{sec:validation}
\subsection{Boundary data and truncation}
At positive deficit the interior solution has the Gauss
representation~\RedCite{Gauss,GaussDerivative}
\begin{equation}
 y(r)=a_0r^\ell\,{}_2F_1(\alpha,\beta;\ell+1;zr^2),\qquad
 z=\frac{d}{1+d},\qquad
 \alpha,\beta=\frac{\ell+1/2\ \pm\sqrt{1/4+k^2/d-2\xi}}{2}.
 \label{hyp}
\end{equation}
In Table~\ref{tab:tails} the reference slope follows by differentiating the
Gauss function with respect to $z r^2$ and using the radial chain rule at $r=1$.
We use 80 decimal digits for the comparison and set $N=40$, $E=0.02$, and
$a=0.01$ in the bound. In each row the differences from the hypergeometric
boundary data lie below $U_N$ and $V_N$. The supplement gives a second
comparison at the higher benchmark truncation order.

\begin{table}[!htbp]
\centering
\caption{Observed boundary errors and bounds at $N=40$. The subscript
$\mathrm{hyp}$ denotes Eq.~\BlueEqref{hyp}.}
\label{tab:tails}
\begin{tabular}{rrrrrrrr}
\toprule
$k$ & $\ell$ & $\xi$ & $\epsilon$ & $|u_N-u_{\rm hyp}|$ & $U_N$ & $|v_N-v_{\rm
hyp}|$ & $V_N$\\
\midrule
4 & 0 & 0 & .01 & $3.45\times 10^{-71}$ & $1.21\times 10^{-41}$ & $2.83\times
10^{-69}$ & $1.00\times 10^{-39}$ \\
4 & 3 & .125 & .02 & $2.61\times 10^{-62}$ & $1.73\times 10^{-43}$ & $2.22\times
10^{-60}$ & $1.49\times 10^{-41}$ \\
8 & 5 & .125 & .002 & $3.73\times 10^{-59}$ & $1.67\times 10^{-35}$ &
$3.24\times 10^{-57}$ & $1.47\times 10^{-33}$ \\
\bottomrule
\end{tabular}
\end{table}

\subsection{First deficit derivative}
We evaluate $\partial_\epsilon\vartheta_\ell=\operatorname{Im}(F_\epsilon/F)$
using the differentiated recurrence. The comparison uses a centered difference
of the determinant,
\begin{equation}
 D_h=\operatorname{Im}\frac{F(k,\epsilon+h)-F(k,\epsilon-h)}{2hF(k,\epsilon)} .
\end{equation}
Both series calculations retain terms through $n=160$ and use 40 decimal
digits. We evaluate the Bessel-order derivative by multiprecision
differentiation. For the reference we differentiate the phase of the
hypergeometric determinant at 65 decimal digits. Table~\ref{tab:bench}
reports centered-difference errors at $h=10^{-6}$. At $h=10^{-4}$, the
errors in the supplement are larger in every mode. The differentiated
recurrence gives the smaller discrepancy at either step.

For the ODE comparison we start at $r=0.025$ with a regular series through
$n=12$ and propagate $w=r^{-\ell}y$ and $w'$ to $r=1$. The leading series
coefficient is one. The double-precision DOP853 tolerances are $3\times10^{-14}$
(relative) and $3\times10^{-16}$ (absolute). We perform two extrapolations in
$h^2$ using the centered differences at
$h=2\times10^{-4},\,10^{-4},\,5\times10^{-5}$. The reference for this comparison
is again the derivative from the hypergeometric solution. The supplement records
a second tolerance test and the square-well comparison.

\begin{table}[!htbp]
\centering
\caption{First deficit derivative. The last three columns give absolute
discrepancies from the hypergeometric reference.}
\label{tab:bench}
\begin{tabular}{cccrrrr}
\toprule
$(k,\ell)$ & $\xi$ & $\epsilon$ & Reference & Recurrence & $D_{10^{-6}}$ & ODE
\\
\midrule
$(4,0)$ & 0 & .002 & -2.596586362 & $1.4\times 10^{-39}$ & $2.8\times 10^{-12}$
& $2.2\times 10^{-11}$ \\
$(4,2)$ & 0 & .002 & -0.4343429265 & $4.1\times 10^{-40}$ & $6.7\times 10^{-13}$
& $2.2\times 10^{-11}$ \\
$(4,4)$ & .125 & .01 & -0.01985119939 & $1.4\times 10^{-40}$ & $4.6\times
10^{-14}$ & $1.2\times 10^{-12}$ \\
$(4,8)$ & .125 & .01 & $-6.659265335\times 10^{-7}$ & $6.4\times 10^{-44}$ &
$1.4\times 10^{-17}$ & $4.6\times 10^{-15}$ \\
$(8,4)$ & 0 & .002 & -0.9751790594 & $1.3\times 10^{-38}$ & $1.3\times 10^{-12}$
& $3.5\times 10^{-12}$ \\
$(8,8)$ & .125 & .01 & -0.01161374923 & $2.2\times 10^{-39}$ & $1.3\times
10^{-13}$ & $3.5\times 10^{-12}$ \\
\bottomrule
\end{tabular}
\end{table}

\subsection{Exterior Airy comparison}
Let $t=(k-\nu)/\nu^{1/3}$ and
$A(t)=-\operatorname{Bi}(-2^{1/3}t)+\ii\operatorname{Ai}(-2^{1/3}t)$. For $t$ in
a fixed compact interval and $\nu\to\infty$, the leading transition forms
are~\RedCite{DLMFTransition,DLMFAiry}
\begin{align}
 H_\nu(k)&=2^{1/3}\nu^{-1/3}\big[A(t)+O(\nu^{-2/3})\big],\\
 kH_\nu'(k)&=2^{1/3}\nu^{1/3}\big[A'(t)+O(\nu^{-2/3})\big].
\end{align}
For the numerical comparison, use the order-$j$ approximant
\begin{equation}
 H_\nu^{\mathrm{A},j}(k)=2^{1/3}\nu^{-1/3}
 \left[A(t)\sum_{m=0}^{j}\frac{P_m(t)}{\nu^{2m/3}}
 -A'(t)\sum_{m=0}^{j-1}\frac{Q_m(t)}{\nu^{2(m+1)/3}}\right],
 \label{airytrunc}
\end{equation}
where $P_m,Q_m$ are the DLMF transition polynomials~\RedCite{DLMFTransition}.
Here
$A'$ differentiates with respect to $t$, which accounts for the minus sign. We
use $j=2,3$, differentiate Eq.~\BlueEqref{airytrunc} with respect to $k$ at
fixed
$\nu$, and replace the two exterior factors in $F$. All three determinants use
the same hypergeometric interior data. For the deficit derivative we hold $k$
and $\ell$ fixed after choosing the sample location, so
\begin{equation}
 \left.\partial_\epsilon t\right|_{k,\ell}
 =-\ell\nu^{-1/3}\left(1+\frac{t}{3\nu^{2/3}}\right).
\end{equation}
The order-three approximation improves the sampled sensitivities in
Table~\ref{tab:airy}. The supplement also records the results at $t=-2,-1,0,2$
for $\ell=160,320,640$. A uniform sensitivity estimate would require control of
the differentiated relative determinant error, including the variation of $t$
with deficit.

\begin{table}[!htbp]
\centering
\caption{Absolute errors of the exterior Airy approximations in
$\partial_\epsilon\vartheta_\ell$ at $\epsilon=0.01$, $\xi=1/8$, and $t=1$.}
\label{tab:airy}
\begin{tabular}{rrrr}
\toprule
$\ell$ & Order two & Order three & Error ratio \\
\midrule
20 & $9.1334\times 10^{-2}$ & $1.5687\times 10^{-2}$ & 5.82 \\
40 & $3.5535\times 10^{-2}$ & $3.8215\times 10^{-3}$ & 9.30 \\
80 & $1.3916\times 10^{-2}$ & $9.3939\times 10^{-4}$ & 14.81 \\
160 & $5.4750\times 10^{-3}$ & $2.3231\times 10^{-4}$ & 23.57 \\
320 & $2.1608\times 10^{-3}$ & $5.7676\times 10^{-5}$ & 37.46 \\
640 & $8.5450\times 10^{-4}$ & $1.4355\times 10^{-5}$ & 59.52 \\
\bottomrule
\end{tabular}
\end{table}

\subsection{Mixed frequency--deficit derivative}
Define $T_\ell=2\partial_k\vartheta_\ell$ using the dimensionless frequency of
Sec.~\ref{sec:core-series}. Then
\begin{equation}
 \partial_\epsilon T_\ell
 =2\operatorname{Im}\left(\frac{F_{k\epsilon}}{F}
 -\frac{F_kF_\epsilon}{F^2}\right).
\end{equation}
Table~\ref{tab:mixed} compares multiprecision differentiation of the series
determinant with a centered difference of $T_\ell$ at step $10^{-4}$.
Appendix~\ref{sec:jost} gives the conversion to the density-of-states difference
between the core and point references.

\begin{table}[!htbp]
\centering
\caption{Mixed phase response at $\epsilon=0.01$ and $\xi=1/8$. The last column
gives the absolute difference between the two derivative estimates.}
\label{tab:mixed}
\begin{tabular}{rrrr}
\toprule
$k$ & $\ell$ & $\partial_\epsilon T_\ell$ & Absolute discrepancy\\
\midrule
4 & 0 & -1.28501925 & $1.05\times 10^{-8}$ \\
4 & 1 & -1.22282509 & $2.00\times 10^{-9}$ \\
4 & 2 & -0.79696243 & $9.66\times 10^{-9}$ \\
8 & 1 & -1.28195942 & $7.05\times 10^{-9}$ \\
8 & 2 & -1.19456421 & $4.30\times 10^{-9}$ \\
8 & 3 & -1.02962597 & $1.18\times 10^{-8}$ \\
\bottomrule
\end{tabular}
\end{table}

\section{Conclusion}\label{sec:conclusion}

For this core the differentiated Frobenius recurrence can be evaluated at the
flat limit with the same coefficients used at positive deficit. The bounds $U_N$
and $V_N$ quantify the loss in the two surface data when the series is stopped
at $N$. They enter the phase-sensitivity bound through $B_F$ and $B_G$, with
$|F_N|-B_F$ providing the lower bound on the denominator. The real-axis
Wronskian and uniform decrease of the interior tail make this denominator
positive for sufficiently large $N$ at each fixed mode.
Equation~\BlueEqref{phase} then gives the phase error by integrating the
sensitivity bound.

Table~\ref{tab:bench} tests the first derivative six times against the same type
of hypergeometric reference. It separates the error from using a centered
difference from the error incurred when the radial solution is obtained by ODE
integration. The largest relative ODE discrepancy is below $7\times10^{-9}$. In
Table~\ref{tab:airy}, for $t=1$ the ratio of the second-order to third-order
Airy error ranges from 5.82 to 59.52 across the displayed modes.
Appendix~\ref{sec:jost} gives the phase convention needed to express the mixed
derivative in terms of the core--point density of states.

An integrated vacuum energy samples modes in which both $k$ and $\ell$ grow. The
bounds here therefore need a joint counterpart, including control through the
exterior turning region, before they can justify the angular sum and the
momentum integral with the geometric subtraction.

\section*{Data availability}

The Python program and CSV tables are available from the corresponding author
upon reasonable request. Supplemental Material~\RedCite{NumericalSupplement}
lists the files and explains how to run the program. The archive has no public
repository record.

\appendix
\section{Real-axis Jost and phase conventions}\label{sec:jost}
For a core of radius $r_0$, a physical wave number $k_{\rm phys}>0$ has the
dimensionless value $K=k_{\rm phys}r_0$. Thus $K$ here is the $k$ of the main
text. In the
ballpoint-pen geometry~\RedCite{GrahamWeigel2026}, the regular interior solution
is
proportional to the Ferrers function $P_{\lambda}^{-\ell}(x(r))$, with
\begin{equation}
 x(r)=\sqrt{1-\frac{d}{\sigma^2}\frac{r^2}{r_0^2}},\qquad
 \lambda=-\frac12+\frac12\sqrt{1-8\xi+\frac{4K^2}{d}},\qquad d=\sigma^2-1.
\end{equation}
Let $U=P_{\lambda}^{-\ell}(1/\sigma)$ and
$V=r_0\partial_r P_{\lambda}^{-\ell}(x(r))|_{r_0^-}
=-(d/\sigma)P_{\lambda}^{-\ell\,\prime}(1/\sigma)$, where the prime on $P$
differentiates its argument. With $\nu=\sigma\ell$, the outgoing determinant is
\begin{equation}
 D_\ell(k_{\rm phys})=K H_\nu^{(1)\prime}(K)U-H_\nu^{(1)}(K)V .
\end{equation}
In the Jost formula of Ref.~\RedCite{GrahamWeigel2026}, the combination of
boundary
values is $\sigma D_\ell$. Thus
\begin{equation}
 \boxed{\mathcal F_\ell(k_{\rm phys})=
 \frac{\pi K^\ell\exp(\ii\pi\ell\epsilon/2)}
 {2\ii\sqrt{\sigma}\,d^{\ell/2}}D_\ell(k_{\rm phys})},
 \qquad \sigma>1 .
 \label{physicalJost}
\end{equation}
The near-axis coefficient of $P_\lambda^{-\ell}(x(r))$ in $(r/r_0)^\ell$ is
$(\sqrt d/(2\sigma))^\ell/\ell!$. Multiplying the Ferrers solution by
$(K\sigma/\sqrt d)^\ell$ therefore gives the normalization in
Sec.~\ref{sec:core-series}. On the real axis $Y_\nu+\ii
J_\nu=\ii\overline{H_\nu^{(1)}}$. With this normalization,
Eq.~\BlueEqref{physicalJost} becomes
\begin{equation}
 \mathcal F_\ell(k_{\rm phys})
 =\frac{\pi}{2\sigma^{\ell+1/2}}
 \exp(\ii\pi\ell\epsilon/2)\,\overline{F(K,\epsilon)} .
 \label{JostRegular}
\end{equation}
Equation~\BlueEqref{JostRegular} gives $\mathcal F_\ell\to1$ as
$\epsilon\downarrow0$, since $F(K,0)=2/\pi$. The supplement compares the two
forms numerically.

On branches continuous from zero deficit, the Jost phase is
\begin{equation}
 \delta_\ell^{\rm J}(k_{\rm phys},\epsilon)
 =-\arg\mathcal F_\ell(k_{\rm phys})
 =\vartheta_\ell(K,\epsilon)-\frac{\pi\ell\epsilon}{2}.
\end{equation}
For a point-string reference of the same deficit, the real-axis
density-of-states identity of Ref.~\RedCite{GrahamWeigel2026} gives
\begin{equation}
 \rho_\ell^{\rm core}-\rho_\ell^{\rm point}
 =\frac{1}{\pi}\partial_{k_{\rm phys}}\delta_\ell^{\rm J}
 =\frac{r_0}{2\pi}T_\ell .
\end{equation}
The conical offset contributes to a first deficit derivative of the phase itself
and drops out of its frequency derivative.

\section{Finite angular-sum diagnostic}\label{sec:finite}
A weighted sum tests the implementation across many fixed modes. For $\ell\geq1$
set $w_\ell=1$ for $\ell\leq4k$, $w_\ell=8k/\ell-1$ for $4k<\ell<8k$, and
$w_\ell=0$ for $\ell\geq8k$. Use $w_0=m_0=1$ and $m_\ell=2$ for $\ell\geq1$. In
units of the core radius, define
\begin{align}
 f(k,\epsilon)&=\sum_{\ell<8k}m_\ell w_\ell\vartheta_\ell(k,\epsilon)
 -\frac{k^2}{4}\Delta A-b,\\
 \Delta A&=-\frac{\pi\epsilon}{(1+\epsilon)(2+\epsilon)},\qquad
 b=-\frac{\pi\epsilon(\epsilon+12\xi)}{12(1+\epsilon)} .
\end{align}
Here $\Delta A$ is the dimensionless area change relative to the point
cone~\RedCite{GrahamWeigel2026}. The function $b$ is a chosen,
frequency-independent subtraction in this diagnostic. With
$f_j=\partial_\epsilon^j f(k,0)$ we report
\begin{align}
 r&=f(k,\epsilon)-\epsilon f_1-\epsilon^2 f_2/2,\\
 Q_\epsilon&=\partial_\epsilon\left(\frac{f(k,\epsilon)-\epsilon
f_1}{\epsilon^2}\right)
 =\frac{\epsilon\partial_\epsilon f(k,\epsilon)-2f(k,\epsilon)+\epsilon
f_1}{\epsilon^3}.
\end{align}
The derivatives at zero use the same finite weights as the values at positive
deficit. The implementation unwraps by adjacent determinant ratios on 16 equal
steps and compares with the eight-step grid. This tests the sampled phase path.
The taper and subtraction define the diagnostic. A physical spectral limit would
require a separate convergence analysis.

\begin{table}[!htbp]
\centering
\caption{Finite angular-sum diagnostic. The factor $k^{5/2}$ is used to display
the sample values.}
\label{tab:finite}
\begin{tabular}{rrrrr}
\toprule
$k$ & $\xi$ & $\epsilon$ & $k^{5/2}r/\epsilon^3$ & $k^{5/2}Q_\epsilon$\\
\midrule
4 & 0 & .002 & -0.0481238256 & -0.0488787023 \\
4 & 0 & .01 & -0.0510665965 & -0.0546481486 \\
4 & .125 & .002 & -0.0136375138 & -0.0138022023 \\
4 & .125 & .01 & -0.0142756812 & -0.0150474882 \\
8 & 0 & .002 & 0.0238493071 & 0.0258949251 \\
8 & 0 & .01 & 0.0318478134 & 0.0415956128 \\
8 & .125 & .002 & 0.0073420242 & 0.0078371097 \\
8 & .125 & .01 & 0.0092701404 & 0.0116101939 \\
12 & 0 & .002 & 0.0048073486 & 0.0015477260 \\
12 & 0 & .01 & -0.0081207366 & -0.0240589031 \\
12 & .125 & .002 & 0.0001406266 & -0.0006697565 \\
12 & .125 & .01 & -0.0030620601 & -0.0069962406 \\
\bottomrule
\end{tabular}
\end{table}
\FloatBarrier

\end{document}